\documentclass[conference]{IEEEtran}
\IEEEoverridecommandlockouts
\usepackage{cite}
\usepackage{amsmath,amssymb,amsfonts}
\usepackage{algorithmic}
\usepackage{graphicx}
\usepackage{textcomp}
\usepackage{xcolor}
\usepackage{booktabs}
\usepackage{array}
\usepackage{microtype}
\usepackage{multirow}
\usepackage{url}
\usepackage{tikz}
\usetikzlibrary{positioning,arrows.meta}
\def\BibTeX{{\rm B\kern-.05em{\sc i\kern-.025em b}\kern-.08em T\kern-.1667em\lower.7ex\hbox{E}\kern-.125emX}}
\newcommand{\method}{UniRadio}
\newcommand{\famB}{identity}\newcommand{\famC}{detection}
\newcommand{\famE}{anomaly}

\begin{document}
\bstctlcite{BSTcontrol}
\title{UniRadio: Learning Unified RF Foundation Models\\from Physical and Perceptual Knowledge}

\author{\IEEEauthorblockN{Hao Zhang, Hang Zou, Anis Bara, Brahim Mefgouda, Lina Bariah, and M\'erouane Debbah}
\IEEEauthorblockA{Digital Future Institute, Khalifa University, Abu Dhabi, UAE\\ Emails: \{hao.zhang, hang.zou, anis.bara, brahim.mefgouda, lina.bariah, merouane.debbah\}@ku.ac.ae}}
\maketitle

\begin{abstract}
Recent radio-frequency (RF) foundation models have emphasized larger pre-training datasets and encoder architectures, primarily using self-supervised learning objectives. These models aim to learn reusable representations of in-phase/quadrature (IQ) samples for diverse signal understanding tasks. A key challenge is to learn representations that capture physical signal properties and that are robust to receiver impairments. In this paper, we propose UniRadio, a unified RF foundation model that learns transferable representations from IQ samples through joint supervision from physical signal descriptors and perceptual features extracted by a vision-language model (VLM). We further design a benchmark covering six RF task families to evaluate UniRadio and public RF foundation models. Over five families, the frozen 25M-parameter UniRadio encoder achieves an average score of 74.4, compared with 69.7 for the strongest baseline. On datasets not used during pre-training, UniRadio achieves 68.9 versus 66.0 at a fraction of its inference cost. When combined with spectrogram inputs, UniRadio features improve the accuracy of an RF VLM from 57.0\% to 69.4\% on wideband modulation classification and from 82.4\% to 94.5\% on over-the-air Wi-Fi signal classification. Ablation studies show that physical supervision improves signal classification, detection, and parameter estimation, and enables the 114M-parameter encoder to match the transfer performance of the 25M-parameter encoder. Perceptual supervision provides a small additional improvement.
\end{abstract}
\begin{IEEEkeywords}
RF foundation model, knowledge distillation, vision-language model, radio fingerprinting, few-label learning
\end{IEEEkeywords}

\section{Introduction}
\label{sec:intro}
The growing number of wireless devices and services, including cellular networks, Wi-Fi, radar, and satellite navigation, increases the complexity of the radio environment. Emerging 6G applications, such as integrated sensing and communication, further increase the need for reliable RF signal understanding to support efficient and secure spectrum use. RF signal understanding involves identifying modulation schemes and radio access technologies (RATs), recognizing transmitters, detecting radar and jamming signals, estimating signal parameters, and assessing spectrum occupancy. These tasks are typically addressed by separate deep learning models, each trained on task-specific labeled data. 

However, task-specific networks, including modulation recognition \cite{rml2018}, transmitter fingerprinting \cite{oracle,wisig}, radar detection \cite{cbrs}, interference analysis \cite{rfchallenge} and parameter estimation \cite{radchar}, experience three key limitations. First, they require a large labeled dataset per task, costly to collect and obsolete when hardware or environment changes. Second, they degrade under unseen receiver impairments. Third, these models learn features specific to the data collection setup, limiting their ability to generalize across receivers or acquisition conditions. A fingerprinting network near-perfect on its training receiver drops to about 33\,\% on another \cite{wisig}, and the same devices are much harder to recognize on another day \cite{neuwifibt}.

Foundation models address these limitations by pre-training a shared encoder on unlabeled data and reusing it across downstream tasks, frozen or lightly fine-tuned. SpectrumFM \cite{spectrumfm} uses masked reconstruction and next-slot prediction, EMind \cite{emind} scales masked autoencoding (MAE) to 81M IQ rows, WavesFM \cite{wavesfm_mm} adds spectrogram and channel modalities, and LWM-Spectro \cite{lwm} uses mixture-of-experts (MoE) encoders to learn representations from spectrograms. VLMs have also been used for signal understanding: RF-GPT \cite{seeingradio,rfgpt} feeds rendered views of the signal to a VLM, and MERLIN \cite{merlin} tokenizes IQ through an external encoder and distills a high signal-to-noise ratio (SNR) teacher into a low-SNR student. These models have three key limitations. First, they are evaluated on different task sets, which limits direct comparison, and their evaluation on unseen receivers and devices is limited, so their generalization across acquisition conditions is insufficiently understood. Second, reconstruction-based self-supervised objectives recover the observed waveform, including receiver impairments, and hence do not explicitly encourage receiver-invariant representations. Third, whether larger models transfer better is insufficiently tested for IQ encoders.

This paper proposes \method{}, an RF foundation model that learns IQ representations through supervision from physical signal descriptors and perceptual features. The encoder processes signal windows with simulated receiver impairments and learns to predict features of their unaugmented counterparts. Unlike feature-based recognition \cite{swami2000}, it uses closed-form features as training targets rather than classifier inputs, and unlike distillation \cite{merlin}, its sources are not trained on RF data. Its contributions are twofold. (i) A learning framework, in which a random receiver chain impairs every window and the targets come from closed-form physical descriptors aligned per window and per 16-sample token and from what the vision encoder of a VLM reads from rendered views. (ii) A common evaluation benchmark of six capability families, i.e., task types such as signal classification and parameter estimation, that compares, to our knowledge for the first time, the public RF foundation models under one frozen-probe protocol. It draws on 16 datasets, 10 of them recorded over the air (OTA), with held-out receivers and datasets and explicit leakage rules. Matched controls on the same encoder, data and receiver chain show that most of the transfer comes from the physical sources, that the perceptual source adds a small gain, that token-level physical supervision removes the transfer penalty of a 114M encoder against a 25M one, that in a VLM the encoder's tokens complement the spectrogram, and that the descriptors complement learned features, lifting UniRadio-S from 74.4 to 77.4 when concatenated.

\section{Grounding IQ Representations in Physical and Perceptual Knowledge}
\label{sec:method}

\begin{figure*}[t]\centering
\includegraphics[width=\textwidth]{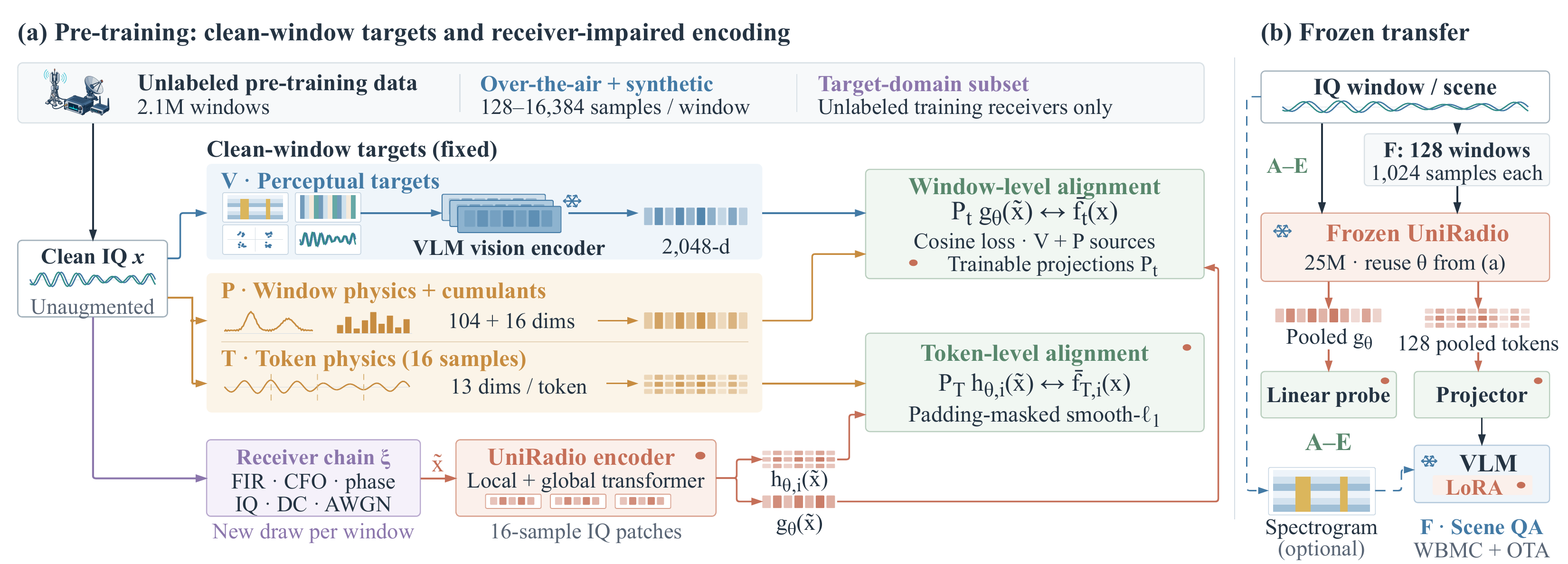}
\caption{\method{}. (a) Fixed V/P/T targets read the clean, unaugmented window $x$; the encoder aligns pooled and local features from a receiver-impaired copy. (b) The frozen encoder serves A--E linear probes. For F, 128 windows of 1,024 samples yield 128 pooled features, mapped by a trained projector to a VLM with trainable low-rank adaptation (LoRA) and optional spectrogram input. Snowflakes mark frozen modules; coral dots mark trainable modules.}
\label{fig:overview}
\end{figure*}
\method{} (Fig.~\ref{fig:overview}) trains an IQ encoder without task labels by making it predict, from a receiver-impaired window, the features that fixed knowledge sources compute on the clean window, i.e., the pre-training window before any synthetic impairment, which in recorded data keeps its own noise and receiver effects. Supervision is applied at the window and the token level, following multi-teacher distillation in vision \cite{amradio}, and descriptor regression as a pretext task has a precedent in speech \cite{pase}. Two things differ here. The sources are closed-form statistics and a frozen vision encoder rather than networks trained on RF data, and they read the clean window while the encoder reads an impaired one.

\subsection{Two Knowledge Sources and Target-Domain Data}
\label{sec:knowledge}
The encoder is grounded in two knowledge sources that emit targets for the clean window, and is also trained on target-domain data. The physical sources are computed in closed form, the perceptual source is learned from web-scale images, and the target-domain data are training-side recordings.

Explicit physical knowledge is what signal-processing theory already states about a waveform in closed form; it is label-free and every dimension has a physical meaning. It enters at two granularities. At the window level (P), 104 descriptors (spectral shape and occupancy, a 32-band log spectrum, envelope, instantaneous-frequency, cyclic, autocorrelation and zero-crossing statistics) and 16 cumulants summarize the window. At the token level (T), 13 local descriptors (power, envelope, instantaneous frequency, residual phase, direct-current (DC) offset, spectral centroid and bandwidth) describe each 16-sample token. The window descriptors capture what decides the class of a stationary signal, such as the modulation order through the cumulants and the occupied band through the spectral shape; the token descriptors follow what changes inside a window, such as bursts, pulses and chirps. Both are computed on the clean window, before the impairments the encoder sees.

Implicit perceptual knowledge is what the vision encoder of a VLM reads from a rendered view of the window. We apply the vision encoder of Qwen2.5-VL-3B \cite{qwen25vl} to a $224\times224$ composite of spectrogram, phase image, constellation and waveform tiles and mean-pool its output into a 2048-d vector (V). It adds a learned description of shape, such as chirp slopes, subcarrier layouts and constellation geometry, that the closed forms do not enumerate. The vision encoder is needed during pre-training only; the deployed encoder runs without it.

Target-domain data, finally, are not a third source of targets but an unlabeled set of recordings from the domain the encoder will serve, added to the pre-training data and grounded by the same two sources; here it is the training-receiver side of the fingerprinting benchmark, 7,020 unique waveforms tiled to 6\,\% of the training steps. It serves identity, whose fingerprint lies in the hardware of specific devices, which generic closed forms and web images describe only in part.

\subsection{Encoder and Objective}
\label{sec:objective}
We use two sizes, \method{}-S (6 local + 2 global layers, width 512, 25M parameters) and \method{}-M (12 + 4, width 768, 114M). A window $x\in\mathbb{C}^{L}$ is normalized to unit root mean square (RMS) and cut into $N=\lceil L/K\rceil$ patches of $K=16$ samples; patch $x_i$ is embedded by a learned matrix $W_p$ from its $2K$ real values and given a sinusoidal position $p_i$, giving the token embedding $e_i$. Tokens are processed in blocks of 64 by a local transformer $\mathcal{T}_{\text{loc}}$ into features $u_i$; the block means $\bar u_w$ are exchanged by a global transformer $\mathcal{T}_{\text{glo}}$ over block positions $q_w$, and a learned matrix $W_c$ returns the context of block $w(i)$ to every token, giving the local features $h_{\theta,i}$ and the pooled feature $g_\theta$, with layer normalization LN and encoder parameters $\theta$ expressed as follows
\begin{equation}
e_i = W_p\,[\mathrm{Re}\,x_i;\,\mathrm{Im}\,x_i] + p_i,\qquad u=\mathcal{T}_{\text{loc}}(e)\ \text{per block},
\label{eq:local}
\end{equation}
\begin{equation}
h_{\theta,i} = \mathrm{LN}\!\big(u_i + W_c\,[\mathcal{T}_{\text{glo}}(\bar u + q)]_{w(i)}\big),\qquad g_\theta=\tfrac{1}{N}\textstyle\sum_i h_{\theta,i}.
\label{eq:global}
\end{equation}

Let $x\sim\mathcal{D}$ be a clean window of the pre-training data, $\tilde{x}=\mathrm{impair}(x;\xi)$ its copy under a random receiver chain $\xi\sim\Xi$ described in Section~\ref{sec:impair}, and $\bar f_t(x)$ the feature of source $t$ ($\bar f_{t,i}(x)$ at token $i$) standardized per dimension over the pre-training data. The encoder parameters $\theta$ and one linear projection $P_t$ per source are the only trainable quantities, and they minimize a window loss $\mathcal{L}_{\text{win}}$ plus a token loss $\mathcal{L}_{\text{tok}}$,
\begin{equation}
\min_{\theta,\{P_t\}}\;\mathbb{E}_{x\sim\mathcal{D},\,\xi\sim\Xi}\Big[\mathcal{L}_{\text{win}}(\theta,x,\tilde{x})+\mathcal{L}_{\text{tok}}(\theta,x,\tilde{x})\Big],
\label{eq:obj}
\end{equation}
where the sources are evaluated on $x$ and the encoder on $\tilde{x}$, for which the encoder predicts every source's features of the clean waveform from the impaired observation. In the window loss, window-level sources $\mathcal{T}_{\text{win}}$ (vision encoder, 104 descriptors and 16 cumulants) are aligned with $g_\theta$ by cosine distance, each with weight $\lambda_t$,
\begin{equation}
\mathcal{L}_{\text{win}}=\sum_{t\in\mathcal{T}_{\text{win}}} \lambda_t\,\Big(1-\cos\big(P_t\,g_\theta(\tilde{x}),\,\bar{f}_t(x)\big)\Big),
\label{eq:win}
\end{equation}
and in the token loss the token-aligned physical source $\mathcal{T}_{\text{tok}}$ (13 descriptors per token) is aligned token by token with the local features by a masked smooth-$\ell_1$ loss $\ell_\delta$ with threshold $\delta=1$, where $m_i$ masks padded tokens,
\begin{equation}
\mathcal{L}_{\text{tok}}=\sum_{t\in\mathcal{T}_{\text{tok}}} \lambda_t\,\frac{\sum_i m_i\,\ell_{\delta}\big(P_t\,h_{\theta,i}(\tilde{x}),\,\bar{f}_{t,i}(x)\big)}{\sum_i m_i}.
\label{eq:tok}
\end{equation}

Under a quadratic approximation and assuming sufficient model capacity, the token loss favors prediction of the conditional mean $\mathbb{E}[\bar f_{t,i}(x)\mid\tilde{x}]$. Descriptors that remain predictable from the impaired input are therefore recovered, while those for which the input provides no information tend to their mean over the training distribution. The weights $\lambda_t$ are 0.5 (vision), 0.3 (physics), 0.2 (cumulants) and 0.5 (token-aligned physics). The window-level weights sum to one, with equal contributions from perceptual and physical supervision, and the token-level weight equals the vision weight. Equal weights of 0.25 yield 73.7 compared with 74.4 (Table~\ref{tab:main}).

\subsection{Asymmetric Impairment}
\label{sec:impair}
The supervision targets are computed from the clean window, while the encoder processes a copy subjected to receiver impairments randomly sampled for each window. These include a unit-energy 5-tap complex finite-impulse-response (FIR) filter with a unit leading tap and four additional taps with real and imaginary parts between $-0.3$ and $0.3$, a carrier-frequency offset (CFO) in $\pm0.01$ cycles per sample, a random phase, IQ gain imbalance in $\pm1.5$\,dB with quadrature skew in $\pm6^\circ$, a DC offset up to 10\,\% of the RMS, and additive white Gaussian noise (AWGN) at 5--30\,dB.

\subsection{Pre-training Data}
\label{sec:pretraining-data}
The pre-training comprises 2.1M unlabeled windows of 128 to 16,384 samples from seven sources: TorchSig \cite{torchsig}, wideband modulation classification (WBMC) scenes \cite{rfgpt}, RadarComm radar--communication mixtures, Panoradio high-frequency (HF) modes, LoRa captures in two setups, POWDER captures and the target-domain subset \cite{wisig}; about 60\,\% is synthetic.
\section{A Capability-Family Benchmark}
\label{sec:bench}
\begin{table}[t]\centering
\caption{Benchmark families and datasets.}
\label{tab:bench}
\scriptsize\setlength{\tabcolsep}{2pt}
\begin{tabular}{@{}l l l l l@{}}
\toprule
Fam. & Dataset & Cls./targets & Metric & Pre-training \\
\midrule
A & Multipath AMR (OTA) \cite{mendeleyamr} & 7 & acc. & held-out \\
A & Multi-RAT (OTA) \cite{multirat} & 5 & acc. & held-out \\
A & rwwc-rat (OTA) & 5 & acc. & held-out \\
A & RadioML2018 \cite{rml2018} & 24 & acc. & held-out \\
A & LTE bandwidth, CBRS (OTA) \cite{cbrs} & 4 & acc. & held-out \\
A & Panoradio HF modes & 18 & acc. & excl. \\
B & WiSig unseen receivers (OTA) \cite{wisig} & 6 tx & acc. & held-out$^\dagger$ \\
B & ADS-B aircraft (OTA) \cite{adsb} & 216 & acc. & held-out \\
B & ORACLE cross-run (OTA) \cite{oracle} & 16 & acc. & held-out \\
B$^\circ$ & Wi-Fi / Bluetooth cross-day (OTA) \cite{neuwifibt} & 9 / 10 & acc. & held-out \\
C & CBRS radar presence (OTA) \cite{cbrs} & 2 & acc. by SINR & held-out \\
D & TorchSig metadata \cite{torchsig} & 4 targets & $R^2$ & excl. \\
D & RadChar pulses \cite{radchar} & 5 targets & $R^2$ & held-out \\
D & CBRS record SINR (OTA) \cite{cbrs} & 1 target & $R^2$ & held-out \\
E & RF Challenge interf. (OTA) \cite{rfchallenge} & 4; SINR & acc.; $R^2$ & held-out \\
E$^\circ$ & GNSS jamming; RFC type & 6; 3 & acc. & held-out \\
F & WBMC easy / hard \cite{rfgpt} & 10 / 57 & acc.\ \cite{rfgpt} & excl. \\
F & X410 Wi-Fi (OTA) & 37 / 4 & acc. & held-out \\
\bottomrule
\end{tabular}
\end{table}
\begin{table*}[t]\centering
\caption{Frozen representations on the five probe families (accuracy or $R^2\times100$); family F in Table~\ref{tab:f}; bold: best pre-trained value.}
\label{tab:main}
\scriptsize\setlength{\tabcolsep}{3.3pt}
\begin{tabular}{@{}l c c l r r r r r r r r r r r@{}}
\toprule
Representation & Sources & Data & Params & A & B & C & D & E & Avg & Unseen & 1\% & 10\% & 100\% & kWin/s  \\
\midrule
Random init (\method{}-S architecture) & -- & none & 25M & 52.5 & 22.3 & 87.1 & 35.3 & 76.6 & 54.8 & 49.7 & 26.3 & 37.7 & 40.9& 13.9  \\
Descriptors P as features & closed form & -- & -- & 71.1 & 48.5 & 94.4 & 53.6 & 96.5 & 72.8 & 67.7 & 44.5 & 55.7 & 60.2& 0.24$^{\mathrm{c}}$  \\
\midrule
SpectrumFM \cite{spectrumfm} & mask, next-slot & 21M IQ rows & 50M & 68.3 & 37.3 & 92.3 & 53.6 & 96.7 & 69.7 & 66.0 & 44.2 & 52.1 & 56.1& 0.43  \\
EMind \cite{emind} & MAE & 81M IQ rows & 112M & 62.1 & 27.0 & 93.2 & 43.2 & 90.4 & 63.2 & 58.2 & 34.1 & 43.4 & 47.8& 0.99  \\
WavesFM, IQ branch \cite{wavesfm_mm} & MAE & 3.2k IQ rows & 7M & 59.0 & 20.7 & 86.2 & 39.3 & 91.0 & 59.2 & 55.1 & 32.2 & 40.1 & 43.7& 25.9  \\
\midrule
WavesFM, spectrogram branch & MAE & 3.2k spectr. & 7M & 59.1 & 29.3 & 96.0 & 53.1 & 92.0 & 65.9 & 59.6 & 40.2 & 45.7 & 47.1& 25.7  \\
LWM-Spectro \cite{lwm} & MAE, MoE & 9.2M synth.\ spectr. & 8M & 58.9 & 38.1 & 83.5 & 53.7 & 84.6 & 63.8 & 58.6 & 37.7 & 44.8 & 49.5& 0.25  \\
Vision encoder V as features & image--text & web (Qwen2.5-VL) & 675M & 69.1 & 42.5 & \textbf{97.8} & 53.2 & 91.4 & 70.8 & 63.9 & 40.1 & 47.1 & 53.3& 0.23  \\
\midrule
\method{}-S, masked reconstruction & none & 2.1M windows & 25M & 70.0 & 41.0 & 94.6 & 59.6 & \textbf{98.6} & 72.8 & 67.5 & 42.6 & 51.7 & 57.0& 13.9  \\
\method{}-S, contrastive & none & 2.1M windows & 25M & 68.9 & 35.6 & 92.7 & 57.2 & 97.2 & 70.3 & 65.0 & 39.2 & 48.9 & 52.8& 13.9  \\
\method{}-S, clean waveform$^\ddagger$ & none & 2.1M windows & 25M & 69.8 & \textbf{45.5} & 95.3 & 59.5 & 98.2 & 73.6 & 67.5 & 41.4 & 51.2 & 57.1& 13.9  \\
\method{}-S, clean waveform, same chain & none & 2.1M windows & 25M & 70.0 & 44.1 & 95.7 & 60.1 & 98.2 & 73.6 & 67.6 & 41.2 & 50.9 & 56.9& 13.9  \\
\midrule
\method{}-S & V & 2.1M windows & 25M & 67.5 & 37.3 & 94.6 & 55.2 & 97.0 & 70.3 & 63.8 & 40.7 & 46.9 & 51.3& 13.9  \\
\method{}-S & V+P & 2.1M windows & 25M & 70.0 & 40.5 & 96.5 & 59.7 & 98.2 & 73.0 & 67.1 & 43.2 & 51.3 & 55.9& 13.9  \\
\method{}-S & P+T & 2.1M windows & 25M & 71.9 & 40.4 & 96.8 & 61.7 & 98.4 & 73.9 & 68.9 & 43.2 & 53.0 & 58.2& 13.9  \\
\method{}-S & V+P+T & 2.1M windows & 25M & \textbf{72.2} & 42.5 & 97.2 & 61.9 & 98.4 & 74.4 & 68.9 & \textbf{44.6} & \textbf{53.5} & \textbf{58.5}& 13.9  \\
UniRadio-S, equal weights & V+P+T & 2.1M windows & 25M & 71.6 & 40.8 & 96.7 & 61.1 & 98.1 & 73.7 & 68.4 & 43.5 & 52.4 & 58.0& 13.9  \\
\method{}-M & V+P & 2.1M windows & 114M & 67.9 & 34.0 & 95.1 & 56.7 & 97.4 & 70.2 & 64.4 & 39.7 & 47.4 & 51.8& 5.0  \\
\method{}-M & V+P+T & 2.1M windows & 114M & 72.0 & 41.3 & 97.1 & \textbf{63.5} & 98.3 & \textbf{74.5} & \textbf{69.1} & 43.8 & 52.1 & 58.0 & 5.0  \\
\bottomrule
\end{tabular}
\end{table*}

A foundation model is most useful when one frozen encoder serves several capabilities, and single datasets saturate (a global navigation satellite system (GNSS) jamming set reaches 99.9\,\% with random weights). We therefore organize the benchmark into \emph{capability families} (Table~\ref{tab:bench}), each scored on its datasets.

\textbf{Families.} A, \emph{signal classification}: modulation, radio-access-technology and protocol recognition, including automatic modulation recognition (AMR). B, \emph{\famB}: transmitter fingerprinting on unseen receivers, across 216 aircraft from automatic dependent surveillance--broadcast (ADS-B) and across software-defined radio (SDR) runs. C, \emph{\famC}: radar presence in Citizens Broadband Radio Service (CBRS) captures by signal-to-interference-plus-noise ratio (SINR) bin. D, \emph{parameter estimation}: regression of SNR, bandwidth, center frequency, occupancy, pulse parameters and record SINR. E, \emph{\famE}: interference presence and type on real mixtures of the RF Challenge (RFC) at known signal-to-interference ratio (SIR), with the true SINR as a regression target. F, \emph{understanding}: the frozen encoder in a VLM answering scene questions.

\textbf{Protocol.} The encoder is frozen and read with its pooled vector by a linear probe trained on each dataset's training split and scored on its test split; the 1, 10 and 100\,\% columns of Table~\ref{tab:main} subsample the training split per class on the five classification sets all rows cover (Multipath AMR, Multi-RAT, rwwc-rat, ORACLE, ADS-B). The family score is the mean of its sets (accuracy, or $R^2\times100$); the headline (Avg) is the mean over A--E, computed only for representations evaluated on all five, and Unseen averages the held-out sets that enter it. Family F, reported separately because it also measures the adapter, uses the easy and hard tasks of RF-GPT's WBMC benchmark \cite{rfgpt}. The easy task identifies the modulation family of each signal in a wideband scene in temporal order, while the hard task identifies its exact class among the 57. The splits are regenerated from the original TorchSig seed to recover the IQ waveforms of the released spectrograms and reproduce their scenes and images. The training, validation and test sets contain 40,000, 1,000 and 2,000 noise-free synthetic scenes of 131,584 samples with 2 to 5 signals. The encoder reads the first 131,072 samples of a scene as 128 windows of 1,024 samples, each encoded to its pooled vector as one token, and a trained two-layer projector maps the tokens into Qwen2.5-VL-3B or the RF-GPT-3B backbone, adapted with LoRA (rank 16; 3 epochs of 5,000 steps at batch 8, learning rate $10^{-4}$), the same budget for every adapted row; released checkpoints get RF-GPT's prompts, and SpectrumFM tokens (1,024 per scene) run on the Qwen backbone only. Greedy answers are scored as in \cite{rfgpt}: the fraction of signals named correctly in time order when the count is right, else zero. On scenes without overlap, \cite{rfgpt} reports 80.0 (easy) and 43.7\,\% (hard) for RF-GPT-3B.

\textbf{Leakage and saturation rules.} Sources used as benchmarks are either held out of pre-training entirely or have their evaluation records removed by id (held-out and excl.~in Table~\ref{tab:bench}); the fingerprinting subset contains the training receivers only ($^\dagger$). A set is excluded as saturated when a random encoder exceeds 99\,\%; the cross-day pair is excluded from the average because every representation stays near the device-type level there (both $^\circ$). Pre-training uses one seed. Differences below about one point are read as ties, and a difference is called significant when its 95\,\% paired-bootstrap interval over the test recordings of the trained checkpoints (2,000 draws shared across arms) excludes zero.
\section{Experiments}
\label{sec:exp}
\begin{figure*}[t]\centering
\includegraphics[width=\textwidth]{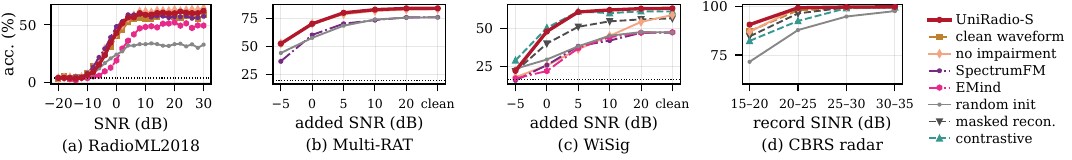}
\vspace{-4pt}
\caption{Accuracy against signal quality (frozen representations, linear probes). (a) RadioML2018 by native SNR. (b) Multi-RAT and (c) WiSig (unseen receivers), probes trained clean and tested under added noise; A--E averages of the controls in (c): 73.4 (no impairment), 70.3 (contrastive), against 74.4. (d) CBRS radar presence by record SINR.}
\label{fig:lowlabel}
\end{figure*}

\subsection{Experimental Settings}
\label{sec:setup}
Encoders are trained for 12 epochs with AdamW (peak learning rate $5\times10^{-4}$ for S and $3\times10^{-4}$ for M, 1,000 warm-up steps, cosine decay, $2^{20}$ samples per step) on one H200 GPU. Baselines (Table~\ref{tab:main}): random initialization of \method{}-S, the sources P and V as features, the public RF foundation models, and three self-supervised models with the same encoder, data and schedule, none tuned: masked reconstruction, contrastive learning with a normalized temperature-scaled cross-entropy (NT-Xent) loss, and a clean-waveform target. Random phase and carrier offset make an absolute clean waveform unidentifiable, so the waveform target drops those rotations ($^\ddagger$) or carries the input's rotation. Probes: standardized features, $\ell_2$-penalized ($10^{-3}$) logistic regression (L-BFGS, 300 iterations) or ridge. EMind gets each set's sample rate (25\,MHz if unknown). Throughput (kWin/s): thousand 4,096-sample windows/s on one H200 (batch 256, bf16, with rendering; $^{\mathrm{c}}$ CPU).

\subsection{One Frozen Encoder, Six Families}
\label{sec:main}
\textbf{Probe families.} \method{} reaches the best five-family average, 74.4 for S and 74.5 for M, against 69.7 for SpectrumFM, the strongest public RF foundation model, and UniRadio-S leads SpectrumFM on every family. Pre-training data differ across models, and ours holds unlabeled training-side recordings of four benchmark sources. On the sets absent from our pre-training (column Unseen) the order is unchanged and the margin is about three points, so most of the gain does not depend on this overlap. Because every target is computed on the clean window while the encoder sees an impaired copy, the encoder is rewarded for features that survive the sampled impairments, which is what a held-out receiver or source requires. P alone averages 72.8, above every public model, because its statistics measure what most tasks ask for, but one vector per window averages out short events such as radar pulses, where the token-trained \mbox{UniRadio-S} gains most (8.3 points on parameter estimation, 2.8 on detection). On identity, the hardest family, P remains strongest, likely because the receiver chain trains \method{} to discount IQ imbalance, DC and carrier offsets, which also carry part of the fingerprint. Concatenated with P, UniRadio-S reaches 77.4 and SpectrumFM 76.3, while random features add 0.3, so P complements learned features.

\begin{table}[t]\centering
\caption{Family F: WBMC accuracy (\%) as defined in \cite{rfgpt}, by signal input to the VLM.}
\label{tab:f}
\scriptsize\setlength{\tabcolsep}{2.4pt}
\begin{tabular}{@{}l*{4}{>{\centering\arraybackslash}p{1.06cm}}@{}}
\toprule
 & \multicolumn{2}{c}{Qwen2.5-VL-3B} & \multicolumn{2}{c}{RF-GPT-3B \cite{rfgpt}} \\
\cmidrule(lr){2-3}\cmidrule(lr){4-5}
Signal input & Easy & Hard & Easy & Hard \\
\midrule
Released checkpoint, no adaptation & 0.5 & 0.0 & 89.6 & 55.7 \\
Spectrogram only (LoRA) & 79.7 & 46.7 & 89.5 & 57.0 \\
Spectrogram + random-init tokens & 79.6 & 46.1 & 89.4 & 57.6 \\
Tokens only, SpectrumFM \cite{spectrumfm} & 85.2 & 22.8 & -- & -- \\
Tokens only, clean-waveform encoder & 91.2 & 39.8 & 91.4 & 39.6 \\
Tokens only, V+P encoder & 90.1 & 42.1 & 90.4 & 42.2 \\
Tokens only, \method{}-S (V+P+T) & 91.5 & 50.2 & 91.2 & 50.3 \\
Spectrogram + SpectrumFM tokens & 94.2 & 54.3 & -- & -- \\
Spectrogram + clean-waveform tokens & 95.3 & 58.6 & 97.8 & 65.3 \\
Spectrogram + \method{}-S tokens & \textbf{96.6} & \textbf{63.0} & \textbf{98.5} & \textbf{69.4} \\
\bottomrule
\end{tabular}
\end{table}
\begin{figure}[t]\centering
\includegraphics[width=\columnwidth]{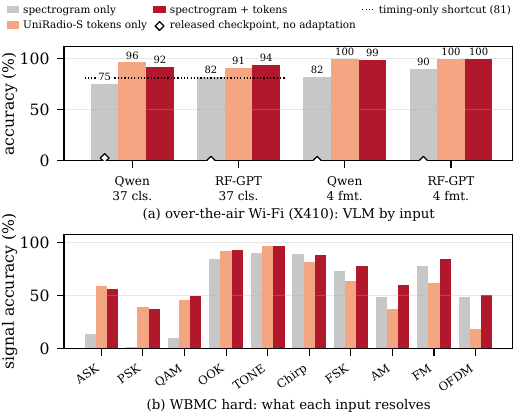}
\vspace{-4pt}
\caption{(a) Over-the-air Wi-Fi: 37 IEEE 802.11 waveforms (four physical-layer formats, every 20\,MHz modulation and coding scheme) recorded with two NI X410 radios at 5.3\,GHz, 131,072-sample scenes; the VLM adapted on the spectrogram alone, on \method{}-S tokens alone, or on both, for the 37-class and the 4-format question (test captures unseen; dotted line: a classifier on burst timing alone). (b) WBMC hard task, Qwen2.5-VL-3B: per-family signal accuracy with the spectrogram alone, the \method{}-S tokens alone, and both.}
\label{tab:levers}
\end{figure}
\textbf{Signal quality and labels.} Fig.~\ref{fig:lowlabel} shows how the encoders degrade with signal quality. \method{}-S keeps its lead over SpectrumFM under added noise on Multi-RAT and WiSig, and in the lowest-SINR CBRS records it detects radar more reliably than the self-supervised controls, conditions in which the receiver chain it was trained under resembles the impairments of the test data. On RadioML2018 SpectrumFM rises fastest at low SNR, consistent with its pre-training on similar synthetic signals, and \method{}-S overtakes it from 12\,dB on. With few labels the encoder matches SpectrumFM at 1\,\% and leads it at 10\,\% (Table~\ref{tab:main}), so the representation remains useful when labels are scarce: a linear probe needs few examples when the features already separate the physical quantities that define the classes. Among the encoders above 70 it also has the highest throughput (column kWin/s), 33 times that of SpectrumFM.

\textbf{Language interface.} Table~\ref{tab:f} presents family F, where the frozen encoder feeds a VLM through a trained projector and LoRA adapters. On the hard task, the exact class of every signal, the spectrogram alone leaves both VLMs below 60\,\%, with or without adaptation. Adding \method{}-S tokens beside the spectrogram lifts them to 63.0 and 69.4, gains of 16.3 and 12.4 points, whereas random tokens change nothing; the gain therefore comes from what the encoder has learned, not from the extra tokens. Among pre-trained token encoders the grounded one leads clearly on the hard task, ahead of the clean-waveform control and SpectrumFM, and its token-level targets account for most of that lead; the differences are smaller on the easy task. Fig.~\ref{tab:levers}(b) shows where the two inputs complement each other: the tokens resolve the orders of ASK, QAM and PSK, which a magnitude spectrogram hardly separates, while the spectrogram resolves the OFDM and AM variants. This is likely because each token summarizes 1,024 complex samples, phase included, whereas each of the 512 spectrogram columns keeps only the magnitude of about 256.

\textbf{Over-the-air Wi-Fi.} The same holds on hardware (Fig.~\ref{tab:levers}(a)). Thirty-seven IEEE 802.11 waveforms recorded with two NI X410 radios were cut into scenes as in WBMC. Neither released VLM recognizes them without adaptation. Adapted on the spectrogram, both reach roughly the accuracy of a classifier that uses only the burst timing of the fixed payload, suggesting that the spectrogram path mainly reads packet lengths and gaps. With the \method{}-S tokens both backbones identify more than 90\,\% of the 37 waveforms and almost all of the four formats, likely because the tokens carry the modulation of each packet, which together with the coding rate sets its modulation and coding scheme (MCS). No X410 recording enters pre-training, so the tokens transfer to new radio hardware.

\subsection{What Moves Transfer}
\label{sec:levers}
\textbf{Pre-training objective.} Table~\ref{tab:main} compares objectives on the same encoder, data and schedule. Grounding in knowledge leads masked reconstruction by 1.6 points and contrastive learning by 4.1, both significant. The strongest knowledge-free control, a clean-waveform target trained under the same receiver chain, comes within one point on the average but stays lower on signal classification, detection and parameter estimation and at 1\,\% labels. Masked reconstruction must predict the observed waveform, receiver impairments included, and contrastive learning keeps whatever separates two views without being told which properties matter. Reconstructing the clean waveform already teaches invariance to the receiver, and the knowledge targets add the structure these capabilities need.

\textbf{Knowledge sources.} Adding the sources one at a time (Table~\ref{tab:main}) shows where the gain comes from. The window-level descriptors lift the vision-encoder target on every family, most on identity and parameter estimation, because they state the spectral and statistical properties that these tasks read directly. The token-level descriptors add a further significant gain on signal classification, identity and parameter estimation and the largest gain on the hard scene task (Table~\ref{tab:f}), since they describe what changes inside a window, which time-ordered scenes and pulse parameters depend on. With the physical targets in place, the perceptual target adds a small gain, mostly on identity, likely because its constellation and phase tiles show each transmitter's amplitude and phase imperfections.

\textbf{Encoder size.} Table~\ref{tab:main} also compares the 25M and 114M encoders. With the window-level sources alone the larger encoder transfers worse, likely because these targets constrain only the pooled vector and leave the local features of a deeper encoder free to fit the pre-training data. With the token-level targets added, the 114M encoder stays level with the 25M one, a significant interaction of 2.9 points.

\subsection{Robustness}
\label{sec:ablation}
\textbf{Receiver chain.} Fig.~\ref{fig:lowlabel}(c) isolates the receiver chain. Under added noise the encoder trained without it loses much of its accuracy on WiSig, whereas \method{}-S keeps 48.0\,\% at 0\,dB against 25.7. Noise is one stage of the chain (5 to 30\,dB), and below that range the accuracy falls gradually. Without the chain the five-family average is also one point lower (73.4). On Multi-RAT the margin over SpectrumFM grows with the noise, from about 8 points on clean captures to about 16 at $-5$\,dB (Fig.~\ref{fig:lowlabel}(b)). The contrastive model trained under the same chain is as robust at low SNR but transfers worse on average, so the chain accounts for most of the robustness and the training target for most of the transfer.

\section{Conclusion}
\label{sec:conclusion}
This paper presented \method{}, whose IQ encoder is pre-trained to reproduce physical descriptors and a vision-encoder embedding of the clean window from a receiver-impaired copy, and a capability-family benchmark that compares the public RF foundation models under one protocol. The window-level descriptors carry most of the transfer and alone exceed the public models; their token-level form adds what changes inside a window, which helps detection and parameter estimation. The perceptual source adds a small gain, mostly on identity, where the learned invariance to the receiver discards part of the fingerprint that the raw descriptors keep. Supervision granularity matters more than size: the 114M encoder matches the 25M one only with token-level targets, so the smaller encoder gives the same average at about three times the throughput. Future work will test the language interface on over-the-air multi-signal scenes and extend the knowledge sources to cross-day identity.

\bibliographystyle{IEEEtran}
\bibliography{refs}
\end{document}